\documentclass[11pt]{article}

\usepackage{fullpage}

\usepackage[utf8]{inputenc}
\usepackage{amsmath}
\usepackage{amsthm}
\usepackage{bbm}
\usepackage{amsfonts}
\usepackage{amssymb}
\usepackage{units}
\usepackage{xcolor}
\usepackage{graphicx}
\usepackage[ruled,linesnumbered]{algorithm2e}
\usepackage{comment}
\usepackage{xfrac}
\usepackage{tikz}
\usetikzlibrary{arrows.meta, positioning}
\usepackage{subcaption}
\let\oldnl\nl
\newcommand{\nonl}{\renewcommand{\nl}{\let\nl\oldnl}}
\usetikzlibrary{arrows.meta,positioning,calc,decorations.pathreplacing}

\usepackage{tikz}
\usetikzlibrary{arrows.meta, positioning}
\usepackage{enumitem}
\tikzset{directed/.style={->, >=Latex, thick}}

\newtheorem{theorem}{Theorem}[section]

\newtheorem{lemma}[theorem]{Lemma}

\title{Sparser Greedy 4-Additive Spanners}

\author{
Avi Kadria
\thanks{Department of Computer Science, Bar-Ilan University, Ramat Gan 5290002, Israel.
E-mail: {\tt avi.kadria3@gmail.com}.
}
\and
Gur Lifshitz
\thanks{Tel Aviv University, Israel.
E-mail: {\tt gurlifshitz@gmail.com}.
}
}

\begin{document}

\maketitle

\begin{abstract}
We consider additive spanners of unweighted undirected graphs. Let
\(G\) be a graph and \(H\subseteq G\). The most naive way to construct an additive spanner is to repeatedly find a pair \( (u,v) \) that violates the desired additive stretch and add a shortest \(u\)-to-\(v\) path to \(H\). Knudsen [SWAT'14] showed that, with suitable initializations, this construction gives additive \(2\)- and \(6\)-spanners matching the best known size bounds, but the additive \(4\) case remained unresolved.

We first show that a modified greedy algorithm constructs an additive \(4\)-spanner with \(O(n^{7/5}\log^{1/5}n)\)
edges. Roughly speaking, the construction repeatedly adds to $H$ any path whose benefit, which is the number of vertex pairs whose current distance it improves, is large compared to the number of new edges it adds.
We then give a deterministic construction with \(O(n^{7/5}(\log\log n)^{1/5})\) edges, improving the edge bound of Chechik~[SODA'13] by a factor of
\((\log n/\log\log n)^{1/5}\).

\end{abstract}
 
\section{Introduction}

Additive spanners are sparse subgraphs that preserve all pairwise distances up to a fixed additive error. Formally, a subgraph \(H\subseteq G\) is an additive \(k\)-spanner of \(G\) if, for every pair of vertices \(u,v\in V\),
\[
d_G(u,v) \le d_H(u,v)\le d_G(u,v)+k.
\]
We call \(k\) the \emph{additive stretch}.
A central question is how sparse such a subgraph can be for any value of \(k\).

There are several other well-studied notions of graph spanners, including multiplicative spanners, mixed multiplicative-additive spanners, and additive spanners whose error depends on \(n\) or on the original distance; see~\cite{tutorial} for a survey. In this work, we focus on purely additive spanners with constant additive stretch.
We focus on even stretch as size bounds for stretch \(2k+1\) carry over to stretch \(2k\) up to constant factors~\cite[Theorem~4.4]{Qi25}. Aingworth et al.~\cite{plusTwo}, with subsequent constructions by Dor et al.~\cite{Dor00}, Roditty et al.~\cite{RodittyThorupZwick05}, and Thorup and Zwick~\cite{TZ06}, showed that every \(n\)-vertex graph admits an additive \(2\)-spanner with \(O(n^{3/2})\) edges. Baswana et al.~\cite{alpha_beta_05} constructed additive \(6\)-spanners with \(O(n^{4/3})\) edges. On the lower-bound side, Abboud and Bodwin~\cite{4/3tight} showed that, for every constant \(\varepsilon>0\), spanners with \(O(n^{4/3-\varepsilon})\) edges must incur polynomial additive stretch; in particular, they cannot guarantee constant additive stretch.

We next focus on additive \(4\)-spanners. Chechik~\cite{Chechik13} gave the first randomized construction with \(O(n^{7/5}\log^{1/5} n)\) edges.
Kavitha and Varma~\cite{KavithaVarma15} obtained the same bound
deterministically.

Al-Dhalaan~\cite{AlDhalaan21} later gave a faster randomized algorithm attaining the same edge bound in \(\widetilde{O}(mn^{3/5})\) time. More recently, Qi~\cite{Qi25} gave a deterministic algorithm producing a spanner with \(O(n^{7/5}\log^{3/5} n)\) edges in \(\widetilde{O}(\min\{mn^{3/5},n^{11/5}\})\) time. These works improve the algorithmic aspects of the \(+4\) result while retaining the same high-level framework as Chechik's original approach.

\paragraph{Knudsen's Greedy Algorithm}
Knudsen~\cite{Knudsen14} later showed that an extremely simple greedy algorithm suffices to recover the known bounds for additive \(2\)- and \(6\)-spanners. His \(k\)-spanner-completion procedure repeatedly finds a pair \(u,v\) satisfying
\[
    d_H(u,v)>d_G(u,v)+k
\]
and adds an entire shortest \(u\)-to-\(v\) path in \(G\) to \(H\). For additive \(2\)-spanners, Knudsen initializes \(H\) as the empty graph. For additive \(6\)-spanners, he initializes \(H\) by adding, for
every vertex \(v\), an arbitrary set of
\(
    \min\{n^{1/3},\deg_G(v)\}
\)
incident edges.\footnote{For simplicity, we omit floor and ceiling signs throughout.} He proves that the resulting constructions have \(O(n^{3/2})\) and \(O(n^{4/3})\) edges, respectively. The analysis is based on measuring the progress made when a violating path is added.
In particular, for the additive \(6\)-spanner, he uses the potential
\begin{equation}
    \label{eq:phi}
    \Phi(H)
    =
    \sum_{(x,y)\in V \times V}
    \max\{0,d_G(x,y)-d_H(x,y)+5\}.
\end{equation}
A pair whose distance strictly decreases to at most \(d_G(x,y)+4\) contributes at least one unit to the increase in \(\Phi\), while \(\Phi(H)\le 5n^2\). Knudsen shows that adding a violating path containing \(t\) new edges increases the potential by \(\Omega(tn^{2/3})\). Hence, each new edge can be charged to \(\Omega(n^{2/3})\) units of potential increase, and the completion phase adds only \(O(n^{4/3})\) edges.

\paragraph{Our Results}

For additive \(4\)-spanners, we cannot guarantee that adding an entire
violating path yields sufficient progress relative to the number of new
edges added. Our main observation is that every violating shortest path
contains a profitable subpath: a shortest path whose increase in
\(\Phi\) is large compared with its number of new edges. This allows us
to avoid searching for violating pairs altogether.

We initialize \(H\) by adding, for every vertex \(v\), an arbitrary set
of \(\min\{n^{2/5}\log^{1/5}n,\deg_G(v)\}\) incident edges. We then
repeatedly add any shortest path \(P\) in \(G\), with
\(P\nsubseteq H\), satisfying
\[
\frac{\Phi(H\cup P)-\Phi(H)}
     {|E(H\cup P)|-|E(H)|}
\ge
\frac{n^{3/5}}{4\log^{1/5}n}.
\]
We prove that if the current subgraph is not a \(4\)-spanner,
then such a path exists. Hence, the process can terminate only after the
additive \(4\) guarantee holds. The pseudocode appears in
Algorithm~\ref{alg:greedy-additive-4}.

\begin{algorithm}[h]
\caption{Greedy additive \(4\)-spanner}
\label{alg:greedy-additive-4}
\SetAlgoNoEnd

Initialize \(H\) with
\(\min\{n^{2/5}\log^{1/5}n,\deg_G(v)\}\)
arbitrary edges incident to each \(v\in V\)\;

\While{There exists a shortest path \( P \subseteq G\) with \( P \nsubseteq H\) such that
\[
\displaystyle
\frac{\Phi(H\cup P)-\Phi(H)}
{|E(H\cup P)|-|E(H)|}
\ge
\frac{n^{3/5}}{4\log^{1/5}n}
\] \label{line:buy-path}
}{
    \(H\leftarrow H\cup P\)\;
}

\Return \(H\)\;
\end{algorithm}

Our first result recovers the edge bound of Chechik~\cite{Chechik13}
and of Kavitha and Varma~\cite{KavithaVarma15} by greedy completion.
\begin{theorem}
\label{thm:greedy-additive-4}
For every undirected unweighted \(n\)-vertex graph \(G\),
Algorithm~\ref{alg:greedy-additive-4} returns an additive \(4\)-spanner
of \(G\) with
\(
    O(n^{7/5}\log^{1/5}n)
\)
edges.
With early stopping (Section~\ref{subsec:early-stopping}), the algorithm runs in
\(O(n^{17/5}\log^{1/5}n)\) time.
\end{theorem}

Our algorithm is the first deterministic construction matching the exact size bound of Chechik's randomized construction.

Recently, we used ChatGPT~6.3 to explore ways to improve this upper bound.
In these discussions, we found a relatively simple modification of our
greedy algorithm that reduces the number of edges to
\(O(n^{7/5}(\log\log n)^{1/5})\).

\begin{theorem}
\label{thm:loglog-intro}
For every undirected unweighted \(n\)-vertex graph \(G\), the deterministic
algorithm in Section~\ref{subsec:greedy-loglog-det} constructs an additive
\(4\)-spanner of \(G\) with \(O(n^{7/5}(\log\log n)^{1/5})\) edges.
With early stopping (Section~\ref{subsec:early-stopping}), the algorithm runs in
\(O(n^{17/5}(\log\log n)^{1/5})\) time.
\end{theorem}

\section{Analysis}
\label{sec:greedy-plus-four}

We first bound the size and then analyze the stretch.
\begin{lemma}
Algorithm~\ref{alg:greedy-additive-4} returns a graph with
\(O(n^{7/5}\log^{1/5}n)\) edges.
\end{lemma}

\begin{proof}
Each summand in~\eqref{eq:phi} lies between \(0\) and \(5\), and hence
\(0\le \Phi(H)\le 5n^2\). Moreover, adding edges can only increase
\(\Phi\).

By Line~\ref{line:buy-path}, whenever a path \(P\) is added, every new
edge is charged to at least
\(\frac{n^{3/5}}{4\log^{1/5}n}\)
units of potential increase. Therefore, the total number of edges added
after the initialization is at most
\[
\frac{5n^2}{n^{3/5}/(4\log^{1/5}n)}
=
20 \, n^{7/5}\log^{1/5}n.
\]

The initialization adds at most
\(n^{7/5}\log^{1/5}n\)
edges. Hence,
\(
|E(H)|=O(n^{7/5}\log^{1/5}n).
\)
\end{proof}

\medskip

It remains to prove that the graph returned by the algorithm is an additive \(4\)-spanner. We show that, as long as a violating pair exists, there is a shortest path whose potential gain per new edge exceeds the threshold of the algorithm.

For the remainder of this section, let
\(
D:=n^{2/5}\log^{1/5}n.
\)
Consider a pair \(u,v\) satisfying \(d_H(u,v)>d_G(u,v)+4\), let \(P\) be a shortest \(u\)-to-\(v\) path in \(G\), and let
\(
t:=|E(H\cup P)|-|E(H)|
\)
be the number of new edges in \(P\).

We obtain two complementary bounds. When \(t\) is small, adding the entire path \(P\) improves all pairs in \(N_H(u)\times N_H(v)\), giving a gain-to-cost ratio \(\Omega(D^2/t)\). When \(t\) is large, some subpath of \(P\) has gain-to-cost ratio \(\Omega(tD/\log n)\).

\begin{lemma}
\label{lem:whole-path-gain}
Let \(P\) be a violating shortest path containing \(t\) new edges. Then
\(
\Phi(H\cup P)-\Phi(H)\ge D^2.
\)
Consequently,
\[
    \frac{\Phi(H\cup P)-\Phi(H)}
         {|E(H\cup P)|-|E(H)|}
    \ge \frac{D^2}{t}.
\]
\end{lemma}

\begin{lemma}
\label{lem:prefix-gain}
Let \(P\) be a violating shortest path containing \(t\) new edges. Then \(P\) contains a subpath \(Q\) (a prefix or a suffix) such that
\[
    \frac{\Phi(H\cup Q)-\Phi(H)}
         {|E(H\cup Q)|-|E(H)|} \ge \frac{tD}{12 \log n}.
\]
\end{lemma}

Assuming Lemmas~\ref{lem:whole-path-gain} and~\ref{lem:prefix-gain}, we can prove that the resulting graph has additive stretch \(4\).
\begin{lemma}
\label{lem:stretch}
Algorithm~\ref{alg:greedy-additive-4} returns an additive \(4\)-spanner.
\end{lemma}

\begin{proof}
Suppose that the algorithm terminates while some pair still violates the additive \(4\) guarantee, and let \(P\) be a shortest path witnessing this violation. By Lemmas~\ref{lem:whole-path-gain} and~\ref{lem:prefix-gain}, \(P\) contains a shortest subpath \(Q\) whose gain-to-cost ratio is at least
\[
    \max\left\{\frac{D^2}{t},\frac{tD}{12\log n}\right\} \ge \frac{D^{3/2}}{\sqrt{12 \log n}} > \frac{n^{3/5}}{4\log^{1/5}n}.
\]
The path \(Q\) should therefore have been added, contradicting termination.
\end{proof}

Before proving the lemmas, we may assume without loss of generality that the first and last edges of \(P\) do not belong to \(H\). Indeed, let \(u,v\) be the endpoints of \(P\), remove its maximal prefix and suffix contained in \(H\), and let \(P'\) be the remaining subpath, with endpoints \(u',v'\). The path \(P'\) contains the same \(t\) new edges as \(P\) and is still violating. Otherwise, combining a \(u'\)-to-\(v'\) path in \(H\) of length at most \(d_G(u',v')+4\) with the removed prefix and suffix would give \(d_H(u,v)\le d_G(u,v)+4\). We may therefore replace \(P\) by \(P'\). We now prove the two lemmas.

\begin{proof}[Proof of Lemma~\ref{lem:whole-path-gain}]
By the initialization, \(|N_H(u)|,|N_H(v)|\ge D\). Fix
\(x\in N_H(u)\) and \(y\in N_H(v)\). Before adding \(P\),
\[
\begin{aligned}
d_G(u,v)+4
    &< d_H(u,v)
    \le 1+d_H(x,y)+1, \quad \text{and hence}\\
d_H(x,y)
    &> d_G(u,v)+2.
\end{aligned}
\]
After adding \(P\), however,
\[
d_{H\cup P}(x,y)
\le 1+d_{H\cup P}(u,v)+1
= d_G(u,v)+2.
\]
Thus, the distance between \(x\) and \(y\) strictly decreases. Moreover,
since \(d_G(x,y)\ge d_G(u,v)-2\),
\[
d_{H\cup P}(x,y)\le d_G(x,y)+4.
\]
Therefore, the contribution of every pair in
\(N_H(u)\times N_H(v)\) to \(\Phi\) increases by at least one.

Finally, \(N_H(u)\cap N_H(v)=\emptyset\), as a common neighbor would imply \(d_H(u,v)\le 2\). Hence there are at least \(D^2\) such pairs, and therefore
\(
    \Phi(H\cup P)-\Phi(H)\ge D^2.
\)
\end{proof}

\begin{proof}[Proof of Lemma~\ref{lem:prefix-gain}]
Let \(P\) be the violating shortest path with endpoints \(u,v\). Enumerate the \(t\) new edges of \(P\) in their order from \(u\) to \(v\). Set \(z_0:=u\), and for \(1\le r\le t\), let \(z_r\) be the endpoint of the \(r\)-th new edge closer to \(v\). Since the first and last edges of \(P\) are new, \(z_t=v\). Each \(z_r\) is incident to a new edge and therefore has degree at least \(D\) in \(H\). Hence, there are at least \((t+1)D\) pairs \((z_r,q)\) with \(q\in N_H(z_r)\), the neighbors of \(z_r\) in \(H\).

Since \(P\) is a shortest path, every vertex has at most three neighbors among \(z_0,\ldots,z_t\); otherwise, two neighbors \(z_r,z_{r'}\) with \(|r-r'|\ge 3\) would give a shortcut. Hence, every vertex of \(N_H(z_r)\) is counted in at most three such pairs, and therefore
\[
    \left| \bigcup_{r = 0}^t N_H(z_r) \right| \ge \frac{(t+1)D}{3} > \frac{tD}{3}.
\]

For each \(q\in\bigcup_r N_H(z_r)\), one of the inequalities
\[
d_H(u,q)>d_G(u,z_r)+1 \qquad \text{ or } \qquad d_H(q,v) > d_G(z_r,v) + 1
\]
holds for \emph{all} \(r\) with \(q\in N_H(z_r)\).
If the first fails for \(r\) and the second for \(s\), then
\(d_P(z_r,z_s)\le 2\) since \(z_r\) and \(z_s\) share the neighbor \(q\)
and \(P\) is shortest. Hence
\[
d_H(u,v)\le d_H(u,q)+d_H(q,v)
\le d_G(u,z_r)+d_G(z_s,v)+2\le d_G(u,v)+4,
\]
a contradiction. After possibly reversing \(P\)\footnote{If we reverse \(P\), we keep the same vertices and relabel each
\(z_r\) as \(z_{t-r}\). In either orientation, the segment between
consecutive vertices \(z_{r-1}\) and \(z_r\) contains exactly one new edge.} and discarding at most half of the vertices, we obtain
a set \(\mathcal Q\subseteq \cup_r N_H(z_r)\) such that
\(
|\mathcal Q|\ge tD/6
\)
and \(d_H(u,q)>d_G(u,z_r)+1\) for every \(q\in N_H(z_r)\cap\mathcal Q\).

For \(0\le i\le t\), let \(P_i:=P[u,z_i]\), which is the subpath between $u$ and $z_i$. By construction, \(P_i\) contains exactly \(i\) new edges; in particular, \(P_0=\{u\}\) and \(P_t=P\). In the rest of the proof, for each \(q\in\mathcal Q\), we will show that there
exists an index \(0<i(q)\le t\) such that adding \(P_{i(q)}\) increases
the potential contribution of each pair
\(
    (z_0,q),(z_1,q),\ldots,(z_{i(q)-1},q)
\)
by at least one. Thus, \(q\) contributes at least \(i(q)\) units to the
potential gain. We will then choose a prefix \(P_k\) for which the total
contribution of all \(q\in\mathcal Q\) with \(i(q)\le k\), divided by
the \(k\) new edges of \(P_k\), is maximized.

For each $q \in \mathcal{Q}$, fix one witnessing index $r$ such that $q \in N_H(z_r)$, and define
\[
    i(q):=\min\left\{
        i:
        d_{H\cup P_i}(u,q)\le d_G(u,z_r)+1
    \right\}.
\]
In other words, \(P_{i(q)}\) is the first prefix for which \(q\) becomes reachable from \(u\) within distance \(d_G(u,z_r)+1\). This is well defined: since \(q\in N_H(z_r)\), adding \(P_r\)
gives
\[
    d_{H\cup P_r}(u,q)\le d_G(u,z_r)+1,
\]
and therefore \(i(q)\le r\).

\begin{figure}[htbp]
\centering
\begin{tikzpicture}[
    vertex/.style={
        circle,
        draw,
        fill=white,
        minimum size=5mm,
        inner sep=0pt
    },
    Hedge/.style={thick},
    GminusH/.style={thick,dashed,color=purple}
]

\draw[green!35, line width=6pt, opacity=0.7, line cap=round] (1.2,0) -- (9.2,0);
\draw[green!35, line width=16pt, opacity=0.7, line cap=round] (4.4,-0.8) -- (4.8,-0.8);
\node[below] at (4.6,-0.5) {$P_{i(q)}$};

\node[vertex, label=above:{$u=z_0$}] (b1) at (1.2,0) {};
\node[vertex,label=above:{$z_1$}] (z1) at (2.4,0) {};

\node at (3.5,0) {$\cdots$};

\node[vertex] (bj) at (4.6,0) {};
\node[vertex,label=above:{$z_j$}] (zj) at (5.8,0) {};

\node at (6.9,0) {$\cdots$};

\node[vertex] (bi) at (8.0,0) {};
\node[vertex,label=above:{$z_{i(q)}$}] (zi) at (9.2,0) {};

\node at (10.3,0) {$\cdots$};

\node[vertex] (br) at (11.4,0) {};
\node[vertex,label=above:{$z_r$}] (zr) at (12.6,0) {};

\node[vertex,label=below:{$q$}] (q) at (12.6,-1.2) {};

\draw[Hedge] (zi) to[out=-55,in=180] (q);
\draw[Hedge]   (zr) -- (q);

\node at (13.7,0) {$\cdots$};

\node[vertex] (bt) at (14.8,0) {};
\node[vertex,label=above:{$z_t=v$}] (zt) at (16.0,0) {};

\draw[GminusH] (b1) -- (z1);

\draw[Hedge] (z1) -- (3.1,0);
\draw[Hedge] (3.9,0) -- (bj);
\draw[GminusH] (bj) -- (zj);

\draw[Hedge] (zj) -- (6.5,0);
\draw[Hedge] (7.3,0) -- (bi);
\draw[GminusH] (bi) -- (zi);

\draw[Hedge] (zi) -- (9.9,0);
\draw[Hedge] (10.7,0) -- (br);
\draw[GminusH] (br) -- (zr);

\draw[Hedge] (zr) -- (13.3,0);
\draw[Hedge] (14.1,0) -- (bt);
\draw[GminusH] (bt) -- (zt);

\end{tikzpicture}
\caption{A shortest path \(P\), where black edges belong to \(H\) and dashed red edges belong to \(G\setminus H\). The prefix \(P_{i(q)}\) (in green) ends at \(z_{i(q)}\), and \(H\cup P_{i(q)}\) contains a \(u\)-to-\(q\) path through \(z_{i(q)}\) of length at most \(d_G(u,z_r)+1\). By adding \(P_{i(q)}\), the contribution of each pair \((z_j,q)\), for \(0\le j<i(q)\), to \(\Phi\) increases by at least \(1\).}
\label{fig:pref}
\end{figure}
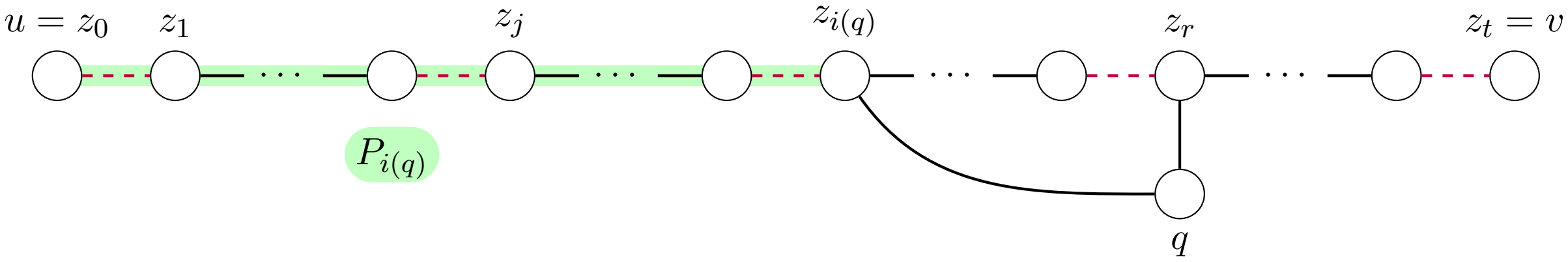

Fix \(q\in\mathcal Q\), let \(z_r\) be its fixed neighbor, and set \(i:=i(q)\). By the minimality of \(i\),
\[
    d_{H\cup P_{i-1}}(u,q)>d_G(u,z_r)+1.
\]
Therefore, for every \(j<i\),
\begin{equation}
    d_{H\cup P_{i-1}}(z_j,q)>d_G(z_j,z_r)+1.
    \label{eq:1}
\end{equation}
Indeed, otherwise, concatenating \(P[u,z_j]\) with such a
\(z_j\)-to-\(q\) path would give
\[
    d_{H\cup P_{i-1}}(u,q)
    \le d_G(u,z_j)+d_G(z_j,z_r)+1
    = d_G(u,z_r)+1,
\]
contradicting the minimality of \(i\).

On the other hand, by the definition of \(i\), after adding \(P_i\)
there is a \(u\)-to-\(q\) path of length at most
\(d_G(u,z_r)+1\). This path must use the \(i\)-th new edge; otherwise,
it would already exist in \(H\cup P_{i-1}\). Replace its prefix up to
\(z_i\) by \(P_i\).\footnote{If we reversed \(P\), the \(i\)-th new edge
starts at \(z_{i-1}\) but need not end at \(z_i\). We then replace the
prefix up to \(z_{i-1}\) by \(P_{i-1}\), which still passes through
every \(z_j\) with \(j<i\).}
Since every prefix of \(P\) is shortest, this does not increase the
length. The resulting walk passes
through every \(z_j\) with \(j<i\), and hence
\begin{equation}
    d_{H\cup P_i}(z_j,q)
    \le d_G(u,z_r)+1-d_G(u,z_j)
    = d_G(z_j,z_r)+1.
    \label{eq:2}
\end{equation}
Thus, adding \(P_i\) strictly decreases the distance between \(z_j\) and \(q\) for every \(j<i\). Moreover, since \(q\in N_H(z_r)\),
\[
d_G(z_j,z_r)\le d_G(z_j,q)+1.
\]
Therefore,
\begin{equation}
    d_{H\cup P_i}(z_j,q)
\le d_G(z_j,z_r)+1
\le d_G(z_j,q)+2
\le d_G(z_j,q)+4.
\label{eq:3}
\end{equation}
Hence, combining \eqref{eq:1}--\eqref{eq:3}, each of the pairs \((z_0,q),(z_1,q),\ldots,(z_{i(q)-1},q)\) increases the potential \(\Phi\) by at least one. Therefore, adding \(P_{i(q)}\) causes \(q\) to contribute at least \(i(q)\) units to the increase in \(\Phi\). See Figure~\ref{fig:pref}.

For \(1\le i\le t\), let
\(
    m_i:=\bigl|\{q\in\mathcal Q:i(q)=i\}\bigr|.
\)
Then
\[
    \sum_{i=1}^t m_i=|\mathcal Q|\ge \frac{tD}{6}.
\]
For every \(1\le k\le t\), each \(q\) with \(i(q)\le k\) contributes
\(i(q)\) units to the increase in \(\Phi\). Therefore,
\[
    \Phi(H\cup P_k)-\Phi(H)
    \ge
    \sum_{i=1}^k i m_i.
\]

By harmonic averaging,
\[
    \max_{1\le k\le t}
    \frac{1}{k}\sum_{i=1}^k i m_i
    \ge
    \frac{\sum_{i=1}^t m_i}{h_t}
    \ge
    \frac{tD}{6h_t},
\]
where \(h_t:=\sum_{i=1}^t 1/i\). Since \(h_t\le 2\log n\), there is
some \(1\le k\le t\) such that
\[
    \frac{\Phi(H\cup P_k)-\Phi(H)}
         {|E(H\cup P_k)|-|E(H)|}
    \ge
    \frac{tD}{12\log n},
\]
where we used that \(P_k\) contains exactly \(k\) new edges. Thus,
\(P_k\subseteq P\) satisfies the claimed bound.
\end{proof}

\section{A Sparser Greedy Additive \(4\)-Spanner}
\label{sec:greedy-loglog}

We improve the size bound of Theorem~\ref{thm:greedy-additive-4}
by changing how much each pair contributes to \(\Phi\).
We defer the precise choice of
parameters to the analysis.

As long as a violating pair exists, the proof of Lemma~\ref{lem:stretch}
with initial degree \(D=n^{2/5}\) gives a shortest path with gain at least
\(n^{3/5}/\sqrt{12\log n}\) per new edge.
Thus, to add only \(O(n^{7/5})\) edges in the greedy loop, it would
suffice to start with \(\Phi(G)-\Phi(H)=O(n^2/\sqrt{\log n})\).

A natural first attempt is to sample a set \(S\) of roughly
\(n^{2/5}\) vertices uniformly at random and add a BFS tree rooted
at each of them. Even on \(K_n\), however, almost all pairs are
then at distance \(2\) in \(H\) and \(1\) in \(G\). Thus, \(\Phi\) can
still increase by \(\Theta(n^2)\), although a single BFS tree
already gives the desired stretch.

\paragraph{Which pairs need full weight?}
We would like to give most pairs weight \(1/\log n\) in~\eqref{eq:phi}.
If this reduces the remaining potential gain to \(O(n^2/\log n)\),
we only need a gain of \(\Omega(n^{3/5}/\log n)\) per new edge.
Let \(P\) be a violating shortest \(u\)-to-\(v\) path with \(t\) new edges.
If \(t\le n^{1/5}\), Lemma~\ref{lem:whole-path-gain} gives us
\(n^{4/5}/(t\log n)\ge n^{3/5}/\log n\) per new edge, even if every pair
it counts receives the lower weight.
For larger \(t\), the bound of \(t\,n^{2/5}/(12\log n)\) in
Lemma~\ref{lem:prefix-gain} already loses a factor of \(\log n\).
We cannot afford to lose this factor again when \(t\) is just above
\(n^{1/5}\).

Which pairs does the prefix argument use?
Consider \(q\in N_H(z_r)\) as in Figure~\ref{fig:pref}.
Recall that \(P_{i(q)}\) is the first prefix whose addition brings
\(q\) within distance \(d_G(u,z_r)+1\) of \(u\).
Adding it improves the distance from \(z_j\) to \(q\) for every
\(j<i(q)\).

\begin{figure}[htbp]
\centering
\begin{tikzpicture}[
    vertex/.style={circle,draw,fill=white,minimum size=5mm,inner sep=0pt},
    Hedge/.style={thick},
    GminusH/.style={thick,dashed,color=purple}
]

\draw[green!35, line width=6pt, opacity=0.7, line cap=round] (1.2,0) -- (9.2,0);
\draw[green!35, line width=16pt, opacity=0.7, line cap=round] (4.4,-0.8) -- (4.8,-0.8);
\node[below] at (4.6,-0.5) {$P_{i(q)}$};

\node[vertex, label=above:{$u=z_0$}] (b1) at (1.2,0) {};
\node[vertex,label=above:{$z_1$}] (z1) at (2.4,0) {};

\node at (3.5,0) {$\cdots$};

\node[vertex] (bj) at (4.6,0) {};
\node[vertex,label=above:{$z_j$}] (zj) at (5.8,0) {};

\node at (6.9,0) {$\cdots$};

\node[vertex] (bi) at (8.0,0) {};
\node[vertex,label=above:{$z_{i(q)}$}] (zi) at (9.2,0) {};

\node at (10.3,0) {$\cdots$};

\node[vertex] (br) at (11.4,0) {};
\node[vertex,label=above:{$z_r$}] (zr) at (12.6,0) {};

\node[vertex,label=below:{$q$}] (q) at (12.6,-1.2) {};

\draw[Hedge] (zi) to[out=-55,in=180] (q);
\draw[Hedge] (zr) -- node[midway,right] {\(1\)} (q);

\node at (13.7,0) {$\cdots$};

\node[vertex] (bt) at (14.8,0) {};
\node[vertex,label=above:{$z_t=v$}] (zt) at (16.0,0) {};

\draw[GminusH] (b1) -- (z1);

\draw[Hedge] (z1) -- (3.1,0);
\draw[Hedge] (3.9,0) -- (bj);
\draw[GminusH] (bj) -- (zj);

\draw[Hedge] (zj) -- (6.5,0);
\draw[Hedge] (7.3,0) -- (bi);
\draw[GminusH] (bi) -- (zi);

\draw[Hedge] (zi) -- (9.9,0);
\draw[Hedge] (10.7,0) -- (br);
\draw[GminusH] (br) -- (zr);

\draw[Hedge] (zr) -- (13.3,0);
\draw[Hedge] (14.1,0) -- (bt);
\draw[GminusH] (bt) -- (zt);

\begin{scope}[blue!75!black, thick]
    \node[vertex, fill=blue!8, label=below:{$s$}]
        (s) at (9.2,-2.6) {};

    \draw (zj) to[out=-75,in=180]
        node[midway,below left,font=\small] {$d_G(z_j,s)$} (s);

    \draw (s) to[out=0,in=220]
        node[midway,below right,font=\small] {$d_G(s,q)$} (q);
\end{scope}
\end{tikzpicture}
\caption{Why the sample must miss \(s\). If the two blue paths
have total length at most \(d_G(z_j,z_r)+3\), following them
and then the edge \(qz_r\) replaces \(P[z_j,z_r]\) at a cost
of at most four extra edges. Sampling \(s\) would therefore
give \(d_H(u,v)\le d_G(u,v)+4\), even if the prefix and suffix
of \(P\) outside \(P[z_j,z_r]\) are missing from \(H\).}
\label{fig:pref-bfs}
\end{figure}
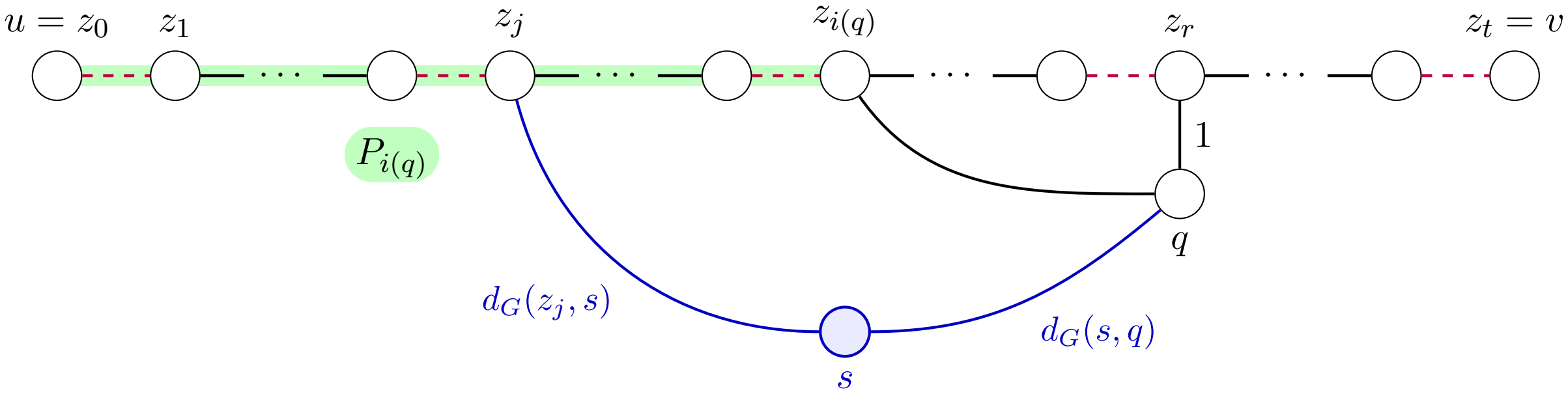

Now suppose that for one such \(j\), some \(s\in S\) satisfies
\begin{equation}
    d_G(z_j,s)+d_G(s,q)\le d_G(z_j,z_r)+3.
    \label{eq:detour-via-root}
\end{equation}
As illustrated in Figure~\ref{fig:pref-bfs}, we can replace
\(P[z_j,z_r]\) by a shortest path from \(z_j\) to \(s\), a shortest
path from \(s\) to \(q\), and the edge \(qz_r\).
The resulting \(u\)-to-\(v\) walk passes through \(s\) and is at
most four edges longer than \(P\). Hence, the BFS tree rooted at
\(s\) alone gives
\[
\begin{aligned}
    d_H(u,v)
    &\le d_G(u,s)+d_G(s,v) \\
    &\le d_G(u,z_j)+d_G(z_j,s)+d_G(s,q)+1+d_G(z_r,v) \\
    &\le d_G(u,z_j)+d_G(z_j,z_r)+4+d_G(z_r,v) \\
    &= d_G(u,v)+4,
\end{aligned}
\]
contradicting the choice of \(P\). Thus, the sample must have
missed \emph{every} vertex \(s\) satisfying~\eqref{eq:detour-via-root}.

\paragraph{How many roots did we miss?}
Every neighbor \(s\) of \(P[z_j,z_r]\) satisfies
\eqref{eq:detour-via-root}. Indeed, we can follow \(P[z_j,z_r]\),
take a two-edge detour to \(s\) and back, and finally traverse
the edge \(z_rq\). Thus, the sample must have missed all these
neighbors.

To ensure that \(P[z_j,z_r]\) has many neighbors, divide \(P\)
into fifths according to the number of new edges. Consider only
vertices \(q\) adjacent in \(H\) to the middle fifth of \(P\).
The middle fifth stays the same when we reverse \(P\), so we can
orient \(P\) as in Lemma~\ref{lem:prefix-gain} and still retain
\(\Omega(t\,n^{2/5})\) distinct choices of \(q\).

For each such \(q\), count only the pairs \((z_j,q)\) with \(z_j\)
in the first fifth of \(P\), that is, \(j<\min\{i(q),t/5\}\).
Since \(i(q)\le r\le 3t/5\), each \(q\) still contributes at least
\(i(q)/3\) pairs. Thus, we lose only a constant factor in the
prefix argument.

By the same counting argument as in Lemma~\ref{lem:prefix-gain},
the sample must therefore have missed at least
\(
    tn^{2/5} / 15\ge n^{3/5}/15
\)
distinct neighbors of \(P[z_j,z_r]\).

\paragraph{Setting the weights.}
The observation above suggests a simple way to assign weights.
After sampling \(S\), for each pair \((x,y)\), we ask how many
vertices \(a\) provide a shorter route between \(x\) and \(y\)
than any of the sampled vertices.

More precisely, if there are at least \(n^{3/5}/15\) vertices
\(a\in V\) satisfying
\[
    d_G(x,a)+d_G(a,y)
    <
    \min_{s\in S}\{d_G(x,s)+d_G(s,y)\},
\]
we give \((x,y)\) weight \(1\). Otherwise, we give it weight
\(1/\log n\).

By the argument above, every pair \((z_j,q)\) we counted receives full weight.

How many pairs receive full weight?
Fix a pair \((x,y)\). For this pair to receive full weight,
the sample must have missed at least the \(n^{3/5}/15\)
vertices \(a \in V\) with the smallest values of
\(d_G(x,a)+d_G(a,y)\).
The probability of this happening is at most
\[
    \left(1-\frac{1}{15n^{2/5}}\right)^{|S|}
    \le \exp\left(-\frac{|S|}{15n^{2/5}}\right).
\]
Thus, choosing \(|S|=\Theta(n^{2/5}\log\log n)\) ensures that each pair receives full weight with probability at most \(1/\log n\). Hence, by linearity of expectation, the expected number of pairs receiving full weight is at most \(n^2/\log n\).

\subsection{Construction}
\label{subsec:greedy-loglog-construction}

As in Algorithm~\ref{alg:greedy-additive-4}, we start by adding
\(\min\{n^{2/5}(\log\log n)^{1/5},\deg_G(v)\}\) arbitrary edges incident to each vertex \(v\). We then sample
\(n^{2/5}(\log\log n)^{1/5}\) vertices independently and uniformly at random from \(V\), and let \(S\) be the set of sampled
vertices. We add a BFS tree rooted at each \(s\in S\) and use \(S\)
to assign a weight to each pair before the greedy loop starts.

We give a pair \((x,y)\) weight \(1\) if at least
\(n^{3/5}(\log\log n)^{4/5}\) vertices \(a\in V\) satisfy
\begin{equation}
    d_G(x,a)+d_G(a,y)
    <
    \min_{s\in S}\bigl\{d_G(x,s)+d_G(s,y)\bigr\}.
    \label{eq:greedy-loglog-weight}
\end{equation}
Otherwise, we give it weight \(1/\log n\).
We denote the weight of \((x,y)\) by \(w(x,y)\).
All weights remain fixed throughout the greedy loop.

Multiplying the contribution of each pair in~\eqref{eq:phi}
by its weight gives the new potential
\begin{equation}
    \Phi_S(H):=
    \sum_{(x,y)\in V\times V}
    w(x,y)\max\{0,d_G(x,y)-d_H(x,y)+5\}.
    \label{eq:phi-loglog}
\end{equation}

\begin{algorithm}[h]
\caption{A sparser greedy additive \(4\)-spanner}
\label{alg:greedy-loglog}
\SetAlgoNoEnd

Initialize \(H\) with
\(\min\{n^{2/5}(\log\log n)^{1/5},\deg_G(v)\}\)
arbitrary edges incident to each \(v\in V\)\;

Sample \(S\) by drawing \(n^{2/5}(\log\log n)^{1/5}\)
i.i.d. uniform vertices from \(V\)\;

For each \(s\in S\), add a BFS tree rooted at \(s\) to \(H\)\;

For each $(x,y)\in V \times V $ set
\[
w(x,y)=
\begin{cases}
1, & \text{if at least } n^{3/5}(\log\log n)^{4/5}
\text{ vertices } a\in V
\text{ satisfy~\eqref{eq:greedy-loglog-weight}},\\
1/\log n, & \text{otherwise}.
\end{cases}
\]

\While{There exists a shortest path \(P\subseteq G\)
with \(P\nsubseteq H\) such that
\[
    \frac{\Phi_S(H\cup P)-\Phi_S(H)}
         {|E(H\cup P)|-|E(H)|}
    \ge \frac{n^{3/5}}{20(\log\log n)^{1/5}\log n}
\] \label{line:buy-path-loglog}
}{
    \(H\leftarrow H\cup P\)\;
}

\Return \(H\)\;
\end{algorithm}

\subsection{Analysis}
\label{subsec:greedy-loglog-analysis}

\begin{theorem}
\label{thm:greedy-loglog}
Algorithm~\ref{alg:greedy-loglog} constructs an additive
\(4\)-spanner with \(O(n^{7/5}(\log\log n)^{1/5})\) edges
in expectation.
\end{theorem}

\begin{lemma}
\label{lem:greedy-loglog-size}
The expected number of edges in \(H\) is
\(O(n^{7/5}(\log\log n)^{1/5})\).
\end{lemma}

\begin{proof}
The initialization and the BFS trees each contribute
\(O(n^{7/5}(\log\log n)^{1/5})\) edges.
It remains to bound the number of edges added by the greedy loop.

Fix a pair \((x,y)\in V\times V\).
For \(w(x,y)=1\), the sample \(S\) must miss the
\(n^{3/5}(\log\log n)^{4/5}\) vertices \(a\in V\) with the
smallest values of \(d_G(x,a)+d_G(a,y)\), breaking ties arbitrarily.
Thus,
\[
\begin{aligned}
    \Pr[w(x,y)=1]
    &\le
    \left(1-\frac{(\log\log n)^{4/5}}{n^{2/5}}\right)^{
        n^{2/5}(\log\log n)^{1/5}}\\
    &\le \exp(-\log\log n)
    \le \frac{1}{\log n}.
\end{aligned}
\]
Since otherwise \(w(x,y)=1/\log n\), we have
\(\mathbb{E}[w(x,y)]\le 2/\log n\).
By linearity of expectation,
\[
    \mathbb{E}[\Phi_S(G)]
    \le 5 \cdot \sum_{(x,y)\in V\times V}\mathbb{E}[w(x,y)]
    \le \frac{10n^2}{\log n}.
\]

Since \(0\le\Phi_S(H)\le\Phi_S(G)\), the condition in
Line~\ref{line:buy-path-loglog} implies that the expected
number of edges added by the greedy loop is at most
\[
    \frac{20(\log\log n)^{1/5}\log n}{n^{3/5}}
    \cdot\mathbb{E}[\Phi_S(G)]
    \le 200\,n^{7/5}(\log\log n)^{1/5}.
\]
\end{proof}

\begin{lemma}
\label{lem:greedy-loglog-stretch}
Algorithm~\ref{alg:greedy-loglog} returns an additive
\(4\)-spanner.
\end{lemma}

\begin{proof}
Let \(P\) be a violating shortest \(u\)-to-\(v\) path with
\(t\) new edges.
Like before, we show that either \(P\) or one of its prefixes or suffixes satisfies the condition in Line~\ref{line:buy-path-loglog}.
As before, assume that the first and last edges of \(P\) are new.

\paragraph{Short paths.}
Suppose that \(t\le 20n^{1/5}(\log\log n)^{3/5}\).
Since every pair has weight at least \(1/\log n\),
Lemma~\ref{lem:whole-path-gain} with \(D=n^{2/5}(\log\log n)^{1/5}\) gives
\[
    \frac{\Phi_S(H\cup P)-\Phi_S(H)}{t}
    \ge \frac{n^{4/5}(\log\log n)^{2/5}}{t\log n}
    \ge \frac{n^{3/5}}{20(\log\log n)^{1/5}\log n}.
\]

\paragraph{Long paths.}
Suppose that \(t>20n^{1/5}(\log\log n)^{3/5}\).
We follow the proof of Lemma~\ref{lem:prefix-gain},
restricting the pairs we count to ensure that each of them
receives full weight.

Recall from Lemma~\ref{lem:prefix-gain} that \(z_0=u\), \(z_i\) is the vertex immediately following the \(i\)-th new edge of \(P\) when traversing it from \(u\) to \(v\), $z_t = v$, and \(P_i=P[u,z_i]\).

Consider only the vertices \(z_r\) with \(2t/5\le r\le 3t/5\).
There are at least \(t/5\) such vertices, each with
at least \(n^{2/5}(\log\log n)^{1/5}\) neighbors in \(H\).
Since every vertex has at most three neighbors on a shortest path,
these vertices have at least
\( t\,n^{2/5}(\log\log n)^{1/5} / 15 \)
distinct neighbors in \(H\).

For each such neighbor \(q\), fix a corresponding \(z_r\).
As in the proof of Lemma~\ref{lem:prefix-gain}, we can orient
\(P\) so that
\[
    d_H(u,q)>d_G(u,z_r)+1
\]
holds for at least half of these neighbors.
Denote the set of these neighbors by \(Q\), so that
\[
    |Q|\ge\frac{t\,n^{2/5}(\log\log n)^{1/5}}{30}.
\]
If we reverse \(P\), we relabel the vertices as in Lemma~\ref{lem:prefix-gain}.

Fix \(q\in Q\).
Recall that \(i(q)\) is the smallest index \(i\) such that
\[
    d_{H\cup P_i}(u,q)\le d_G(u,z_r)+1.
\]
In the proof of Lemma~\ref{lem:prefix-gain}, we showed that
\(i(q)\le r\) and that adding \(P_{i(q)}\) increases the
contribution of every pair \((z_j,q)\) with \(j<i(q)\)
to \(\Phi\) by at least \(1\).

Here, we count only the pairs \((z_j,q)\) with
\(j<\min\{i(q),t/5\}\).
Since \(i(q)\le r\le 3t/5\), each \(q\) still contributes
at least \(i(q)/3\) pairs.

\paragraph{Every pair we count receives full weight.}
Fix one such pair \((z_j,q)\).
Since \(r\ge 2t/5\) and \(j<t/5\), the segment \(P[z_j,z_r]\)
contains \(r-j\ge t/5\) new edges.
By the same counting argument as above, it has at least
\[
    \frac{t\,n^{2/5}(\log\log n)^{1/5}}{15}
    \ge n^{3/5}(\log\log n)^{4/5}
\]
distinct neighbors.
For every such neighbor \(a\), the detour through \(a\)
along \(P[z_j,z_r]\) gives
\[
    d_G(z_j,a)+d_G(a,z_r)\le d_G(z_j,z_r)+2.
\]
Since \(z_r\) is adjacent to \(q\), we have
\[
\begin{aligned}
    d_G(z_j,a)+d_G(a,q)
    &\le d_G(z_j,a)+d_G(a,z_r)+1\\
    &\le d_G(z_j,z_r)+3\\
    &< \min_{s\in S}\{d_G(z_j,s)+d_G(s,q)\}.
\end{aligned}
\]
The last inequality follows from the observation preceding
Figure~\ref{fig:pref-bfs}, since otherwise some \(s\in S\)
would satisfy~\eqref{eq:detour-via-root}, contradicting
the choice of \(P\).
Thus, \(w(z_j,q)=1\).

\paragraph{Bounding the gain.}
We now complete the proof as in Lemma~\ref{lem:prefix-gain}.
Let
\[
    g=\max_{1\le i\le t}
    \frac{\Phi_S(H\cup P_i)-\Phi_S(H)}{i}.
\]
Since each \(q\in Q\) contributes at least \(i(q)/3\) pairs
of full weight and \(P_{i(q)}\subseteq P_i\) whenever
\(i(q)\le i\), for every \(i\in[t]\) we have
\[
    \sum_{\substack{q\in Q\\i(q)\le i}}\frac{i(q)}{3}
    \le \Phi_S(H\cup P_i)-\Phi_S(H)
    \le ig.
\]
Applying the same harmonic averaging as in the proof of
Lemma~\ref{lem:prefix-gain} gives
\[
    \frac{|Q|}{3}
    \le g\sum_{i=1}^{t}\frac{1}{i}
    \le 2g\log n.
\]
Consequently,
\[
\begin{aligned}
    g
    &\ge \frac{|Q|}{6\log n}\\
    &\ge \frac{t\,n^{2/5}(\log\log n)^{1/5}}{180\log n}\\
    &\ge \frac{n^{3/5}(\log\log n)^{4/5}}{9\log n}\\
    &\ge \frac{n^{3/5}}{10(\log\log n)^{1/5}\log n}.
\end{aligned}
\]
Hence, some prefix of \(P\) in the chosen orientation satisfies
the condition in Line~\ref{line:buy-path-loglog}.
\end{proof}

Theorem~\ref{thm:greedy-loglog} follows from
Lemmas~\ref{lem:greedy-loglog-size}
and~\ref{lem:greedy-loglog-stretch}.

\subsection{Making the construction deterministic}
\label{subsec:greedy-loglog-det}

Instead of choosing the roots of the BFS trees at random, we choose them
greedily so that at most \(n^2/\log n\) pairs receive full weight.

For each pair \((x,y)\), take the set of
\(T=n^{3/5}(\log\log n)^{4/5}\) vertices \(a\) with the
smallest values of \(d_G(x,a)+d_G(a,y)\). Break all ties by vertex order.
Build \(S\) by repeatedly choosing a vertex that hits the most unhit sets,
at least a \(T/n\) fraction of them by averaging.
After \(k=n^{2/5}(\log\log n)^{1/5}\) choices, at most
\(n^2(1-T/n)^k\le n^2 e^{-kT/n}\le n^2/\log n\) sets remain unhit.
Only their pairs can have weight \(1\) by~\eqref{eq:greedy-loglog-weight},
so the proof of Lemma~\ref{lem:greedy-loglog-size} gives
\(O(n^{7/5}(\log\log n)^{1/5})\) edges deterministically.
The stretch proof holds for every \(S\). Sorting the candidates for each
pair and updating vertex counts when a set is first hit takes
\(O(n^3\log n)\) time.

\subsection{Running time with early stopping}
\label{subsec:early-stopping}

We analyze a variant of each
algorithm that stops as soon as \(H\) is an additive \(4\)-spanner,
even if profitable paths remain. Every path we add meets the original
threshold, so the size bounds still apply. Compute all distances in
\(G\) and the initial \(H\) by BFS and all weights, if needed, in \(O(n^3)\)
total time. Scan the distance matrices for a violating pair, stopping if
none exists. Take any shortest path in \(G\) for this pair. Test prefixes
and suffixes on separate copies of the matrix for \(H\), inserting one
new edge from each end per round. The stretch proofs guarantee success.

Inserting \(ab\) gives
\(d'(x,y)=\min\{d(x,y),d(x,a)+1+d(b,y),d(x,b)+1+d(a,y)\}\).
Each test thus costs \(O(n^2)\), including the potential update.
If we buy \(k\) new edges, we have run at most \(2k\) tests and keep
the successful copy. Summing over iterations gives \(O(n^3+n^2|E(H)|)\)
time for the final \(H\), hence \(O(n^{17/5}\log^{1/5}n)\) time for
the variant of Algorithm~\ref{alg:greedy-additive-4} and
\(O(n^{17/5}(\log\log n)^{1/5})\) expected time for
the variant of Algorithm~\ref{alg:greedy-loglog}.
With the deterministic choice of roots in Section~\ref{subsec:greedy-loglog-det},
the same bound holds in the worst case, including the \(O(n^3\log n)\)
time to select the roots.

\pagebreak

\bibliographystyle{unsrt}
\bibliography{mybib}

\clearpage
\appendix

\end{document}